# Non-degenerate Subluminal Raman Laser Based Ring Laser Gyroscope

Zifan Zhou[1], Dustin Greenwood[2,*], Michal Hazan[3], Ruoxi Zhu[1], Jason Bonacum[4], Jacob Scheuer[3], and Selim M. Shahriar[1,2]

*[1]Northwestern University, Department of Electrical and Computer Engineering, Evanston, IL 60208, USA*
*[2]Northwestern University, Department of Physics and Astronomy, Evanston, IL 60208, USA*
*[3]Tel Aviv University, School of Electrical Engineering and Computer, Faculty of Engineering, Ramat-Aviv, Tel Aviv 69978, Israel*
*[4]Digital Optics Technologies, Inc., Rolling Meadows, IL 60008, USA*

[*]*dgreenwood@u.northwestern.edu*

## Abstract:

A ring laser gyroscope (RLG) experiences the lock-in effect due to backscattering, which limits the minimum measurable rotation rate (MMRR). Techniques employed to overcome this effect, such as dithering, can introduce unwarranted noise and adds to complexity of the device. Here, we demonstrate a non-degenerate RLG in which the frequencies of the two counter-propagating subluminal Raman lasers differ by a free-spectral-range of the cavity which is large enough to suppress the lock-in effect. This is made possible by making use of Raman gain in two separate Rb vapor cells. Unidirectionality of Raman gain makes it possible for the two lasers to operate independently without cross-talk, and the narrow width of the gain spectrum eliminates multimode lasing. For the Raman laser based RLG, the suppression of the scale-factor due to the positive dispersion is countered by the corresponding reduction in the Schawlow-Townes linewidth. Compared to a typical RLG based on HeNe lasers, the output power of this Raman laser RLG can be much larger. Since the MMRR is proportional to the inverse of the square-root of the output power, the Raman laser based RLG is expected to be more sensitive than the HeNe laser based RLG, with the added advantage of eliminating the need for dithering to avoid the lock-in effect.

Ring laser gyroscopes (RLG) are among the most accurate rotation sensors available. An RLG consists of two counter-propagating lasers in the same cavity. Due to the Sagnac effect[1,2], the frequency of each laser shifts by equal and opposite amounts in the presence of rotation around an axis perpendicular to the plane of the cavity. The most widely used RLGs make use of Helium-Neon lasers[3,4,5,6,7]. In these devices, gain competition between the two directions is reduced by using two isotopes of Ne and by operating close to threshold. The two modes are frequency-degenerate in the absence of rotation. Backscattering couples the degenerate modes, so that below a certain rotation rate their frequencies lock together. This is the lock-in effect[3,4,5], and it limits the minimum measurable rotation rate (MMRR). This constraint can be circumvented, for example, by dithering the apparatus, thereby creating a bias rotation rate beyond the lock-in range. The MMRR is then limited by the stability of that bias, and the dither adds complexity to the device. An alternative approach uses non-degenerate longitudinal modes for different directions. However, this approach cannot be employed in He-Ne RLGs because the difference between the peaks of the gain for the two isotopes of Neon is much smaller than the free-spectral-range (FSR) of the cavity[5,7].

Here, we present results of experimental studies of a ring laser based on Raman gain in $^{85}Rb$ vapor, facilitating non-degenerate operation, thus avoiding the lock-in effect. This is made possible due to several factors: (a) Raman gain occurs primarily in the direction of the Raman pump, (b) the gain peak can be controlled by changing the frequency of the Raman pump, (c) two different gain cells are used for two directions, and (d) polarizing beam splitters are used to prevent the Raman pump for one direction from interacting with the gain cell for the other direction[8]. Because the two directions lase on adjacent longitudinal modes, the beat note is far from zero frequency, and the gyroscope avoids lock-in by design without mechanical dither.

The Raman gain medium also makes the laser strongly dispersive. It can be shown easily that the scale-factor (SF), defined as the ratio between the frequency shift and the rotation rate, is proportional to the inverse of the group index for any value thereof [9,10,11,12,13,14]. The group index in Raman lasers is greater than unity, making it a subluminal laser[15]. On the other hand, the Schawlow-Townes Linewidth (STL) is also predicted to be proportional to the inverse of the square of the group index when its magnitude is greater than or equal to unity, which is the regime of normal dispersion [16,17,18]. This behavior of the STL results from the fact that the rate of energy flow is proportional to the group velocity under normal dispersion[16,17]. The MMRR is directly proportional to the minimum measurable frequency shift (MMFS), which in turn is proportional to the square-root of the STL[3]. Thus, the MMRR is expected to be independent of the group index. Here, we demonstrate measurement of rotation using a non-degenerate subluminal RLG and show that the scale factor is indeed reduced relative to the empty-cavity value by a factor close to an independently measured group-index.

It should be noted that the group-index independent nature of the MMRR is specific to the regime or normal dispersion only, which includes the case of the subluminal RLG. If the RLG is made to operate in the superluminal regime[19,20,21], defined as the condition under which the magnitude of the group index is less than unity, the MMRR will not be independent of the group index. For a superluminal RLG, the scale factor will still be proportional to the inverse of the group index and can be very high when the group index becomes vanishingly small. However, since energy cannot flow faster than the vacuum speed of light, the STL for a superluminal laser is expected to be no larger than what it would be when the group index is unity[9,10,22]. As a result, the MMRR for a superluminal RLG is predicted to be much smaller than that for a conventional RLG, by the factor of the inverse of the group index[9,10].

The schematic of the non-degenerate subluminal Raman RLG is illustrated in Fig. *1*(a). The cavity of the RLG is triangular and consists of two concave high reflectors and one 90% reflectivity plano output coupler, all enclosed in a vacuum chamber. Two vapor cells containing natural mixtures of Rb are placed inside the cavity, and the temperature of the cells are stabilized at 80 °C. However, only one isotope, $^{85}Rb$, is utilized in this experiment. The cavity is enclosed in a vacuum chamber which is evacuated to ~10 mTorr to remove air flows and convection currents. A Raman pump and an optical pump for each direction, clockwise (CW) and counterclockwise (CCW), are coupled into the cavity via polarizing beam splitters, PBS1 and PBS2[8]. The pumps are removed from the cavity through PBS3.

The Raman pumps for both directions are generated from a single laser, operating along the D2 transition, and split into two ports using a non-polarizing beam splitter, BS1. The optical pumps in both directions are also generated from another single laser, operating along the D1 transition, and split into two ports using a non-polarizing beam splitter, BS2. For both the Raman pump and the optical pump, a small part of the light is diverted to a vapor cell for saturated absorption spectroscopy (SAS) before being split into two ports. The halfwave plates are used for rotating the polarizations of various beams, and the lenses are used for matching the cavity modes. A dichroic mirror is used to combine the Raman pump and the optical pump, for each direction. The frequency of the Raman pump for the CW direction is tuned to be ~1 GHz above the peak of the $5S_{1/2}$,F=3 to $5P_{3/2}$ transition. To operate the RLG in two adjacent longitude modes, the CCW Raman pump is up-shifted further by an acousto-optic modulator, AOM1, with a frequency shift of ~80 MHz, before combining it with the optical pump for the CCW direction, as shown in Fig. *1*(b).

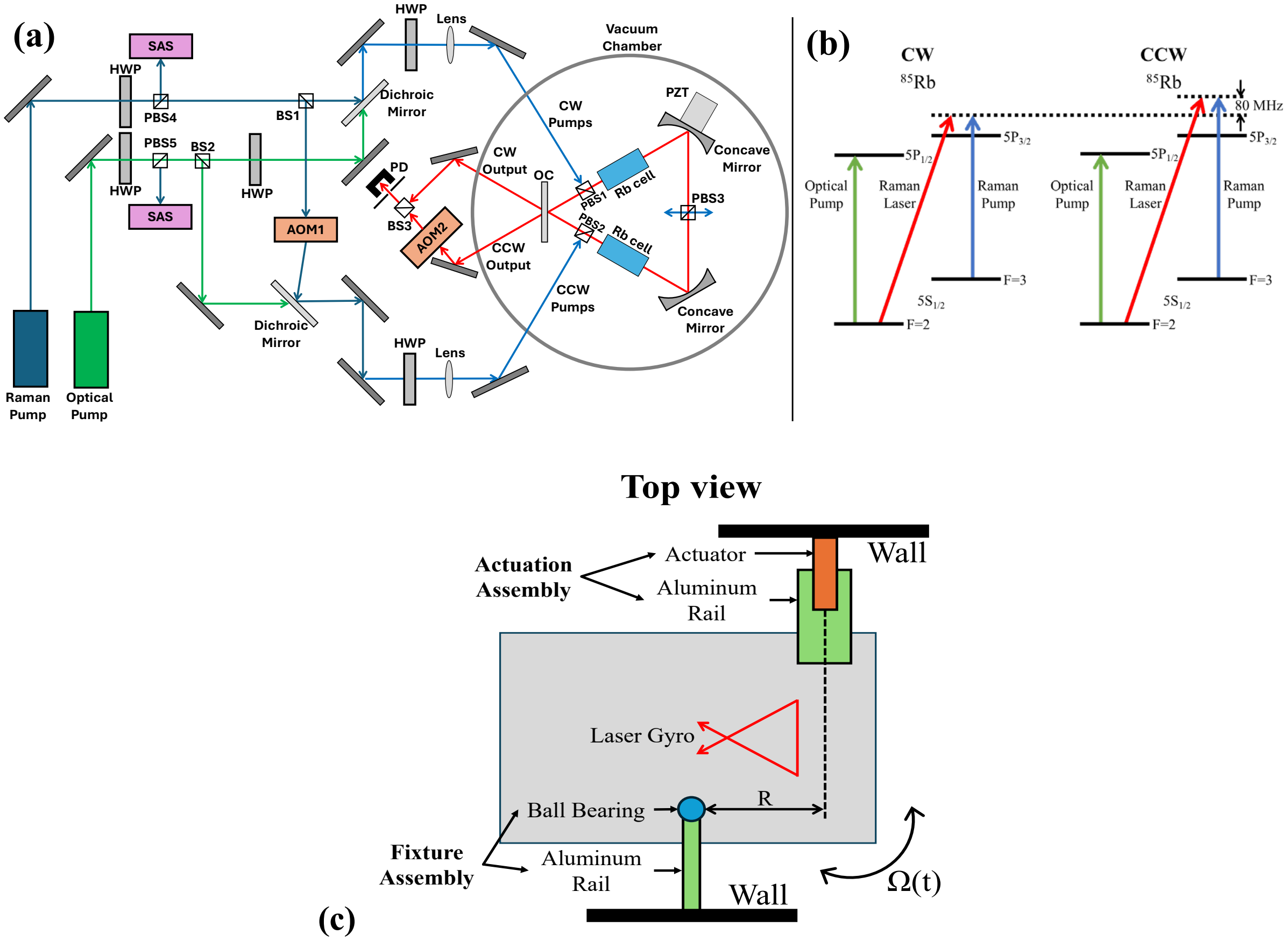

FIG. 1. The schematics of (a) the apparatus of the non-degenerate subuminal Raman RLG, (b) the relevant energy levels and the optical fields in the Rb cells, and (c) the rotation mechanism for the optical bench (top view).

It should be noted that the FSR of the cavity in the presence of the atomic vapor cells is given by the FSR of the empty cavity, divided by the effective group index if it is the same over the span of the FSR, taking into account the fact that the sum of the lengths of the two vapor cells is smaller than the length of the empty cavity. The frequency of the Raman lasers for both directions are such that they occur within the spectral region between the peaks of the $^{87}Rb$ $5S_{1/2}$, F=1 to $5P_{3/2}$ transition and the $^{85}Rb$ $5S_{1/2}$, F=2 to $5P_{3/2}$ transition. In this region, the effective group index is larger than unity at the operating temperature of ~80 °C, since it lies between two absorption peaks. As such, to determine the FSR, we scanned the frequency of a probe laser within this range, and measured the separation between adjacent cavity resonances, in the absence of the Raman pumps and the optical pumps. The choice of the frequency shift of ~80 MHz for the frequency shift produced by AOM1 was based on this measurement. Of course, the actual frequency separation between the spectrally adjacent Raman lasing modes is also affected to a small extent by the localized positive dispersion produced by the Raman gain peaks. The actual frequency shift produced by AOM1 was therefore tuned slightly, as needed, around 80 MHz during the operation of the RLG.

Before the two outputs of the RLG are combined through BS3, the CCW output is downshifted by AOM2 by ~80 MHz to obtain an interference signal with a much lower frequency. A photodetector (PD) is used to capture this interference signal. To test the performance of the RLG, the optical bench that holds the entire apparatus can be rotated in a controlled manner but with a very limited dynamic range due to the large weight and the capacity of the actuation mechanism. The bench is rotated about a ball-bearing pivot by a linear actuator, as shown in Fig. *1*(c); the rotation mechanism and its calibration are described in the supplementary material.

Ideally, the application of a constant rate of rotation would produce a direct and constant shift in the beat signal, which would be easy to measure. However, due to the constraint of the system use for rotating the table, the actual rate of rotation experienced by the RLG varies in steps with time. As such, a careful analysis of the signal is needed to infer the measured rate of rotation during the time window when the rate of rotation is uniform. Using the discrete-time Fourier transform (DTFT) approach described in the supplementary material, we extract the frequency information from the beat signal of the RLG. We apply a periodic, trapezoidal driving signal to the actuator and measure the beat signal using a Data Acquisition Device (DAQ). The recorded signal is then processed using this DTFT approach. The spectrum of the beat signal does not simply contain two frequency components, one corresponding to the clockwise (CW) rotation and the other corresponding to the counterclockwise (CCW) rotation. On the contrary, the beat signal spectrum manifests a more complicated form. We rigorously modeled the driving signal of the actuator, converted that to the optical bench rotation rate, and calculated the expected spectrum of the beat signal. The simulation results are consistent with the experimental observations. A comparison of the experiment spectrum and the simulation result is shown in Fig. *2*. As can be seen, there are multiple frequency components in between the two major peaks. This can be explained by considering the actual waveform of the driving signal of the actuator, as shown in the supplementary material.

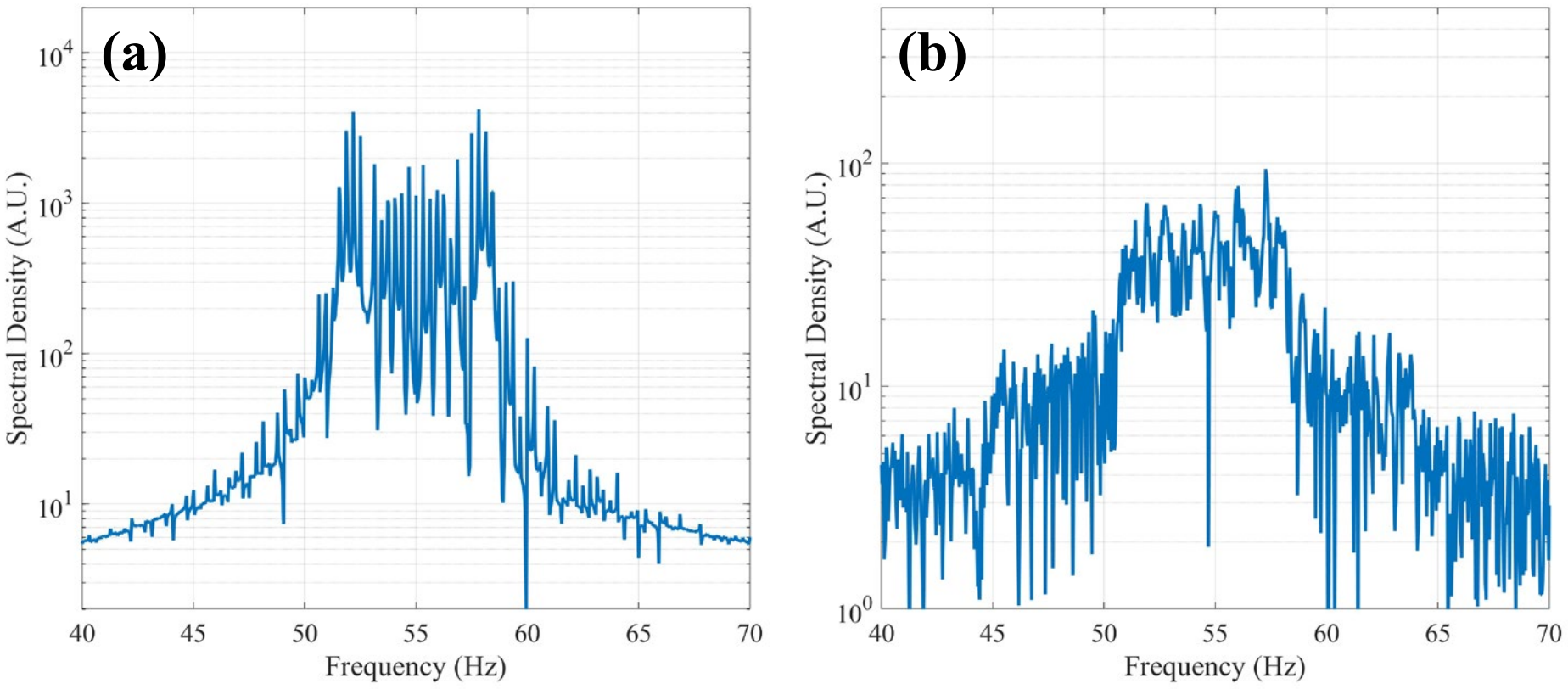

FIG. 2. The spectrum profiles of (a) the simulation result with the maximum frequency shift of 3 Hz, and (b) experiment data for a beat signal centered at ~55 Hz when the optical bench is rotated to produce a maximum frequency shift of ~2.94 Hz.

In the experiment, the typical center frequency is ~50 Hz while the frequency deviation increases linearly with the rotation rate of the optical bench. For the results shown in in Fig. 2, the center frequency was chosen to be ~55 Hz. As can be seen in this figure, the simulation result of the beat signal spectrum is consistent with the experiment data. We can determine the frequency shift caused by the rotation through measuring the minimum and the maximum frequencies of the peaks in the center plateau in Fig. 2(b). The frequency difference between the minimum and the maximum frequencies is then twice the rotation induced frequency shift.

The frequency shift in the beat signal of the RLG caused by rotation can be expressed as:

$$\delta f = \frac{f_0}{c_0} \frac{4\Omega A}{P} \frac{1}{n_g}, \tag{1}$$

where $f_0$ is the stationary center frequency of the laser, $c_0$ is the speed of light in vacuum, $\Omega$ is the rotation rate, $A$ and $P$ are the area and the perimeter of the laser cavity, respectively, and $n_g$. is the group index. The fixed parameters in the experiment are: $f_0 = 3.85 \times 10^{14}$ Hz, $A = 21.0 \text{ cm}^2$, and $P = 24.5 \text{ cm}$. The maximum rotation rate produced by the actuation and fixture assemblies can be calculated from the driving signal applied to the actuator and the distance indicated as $R$ in Fig. *1*(c) using the relation:

$$\Omega_{\max} \approx \frac{v}{R}. \tag{2}$$

For the date shown Fig. *3* (a), (b) and (c), the velocity of the actuator is set to be 1 mm/sec, 2 mm/sec, and 4 mm/sec, respectively. For a group index of unity, the corresponding maximum frequency shift produced by these actuations would be ~29.2 Hz, ~58.5 Hz, and ~117 Hz. The corresponding spectra of the beat signals are shown in Fig. 3. The measured frequency shifts are ~1.88 Hz, ~2.94 Hz, and ~4.38 Hz.

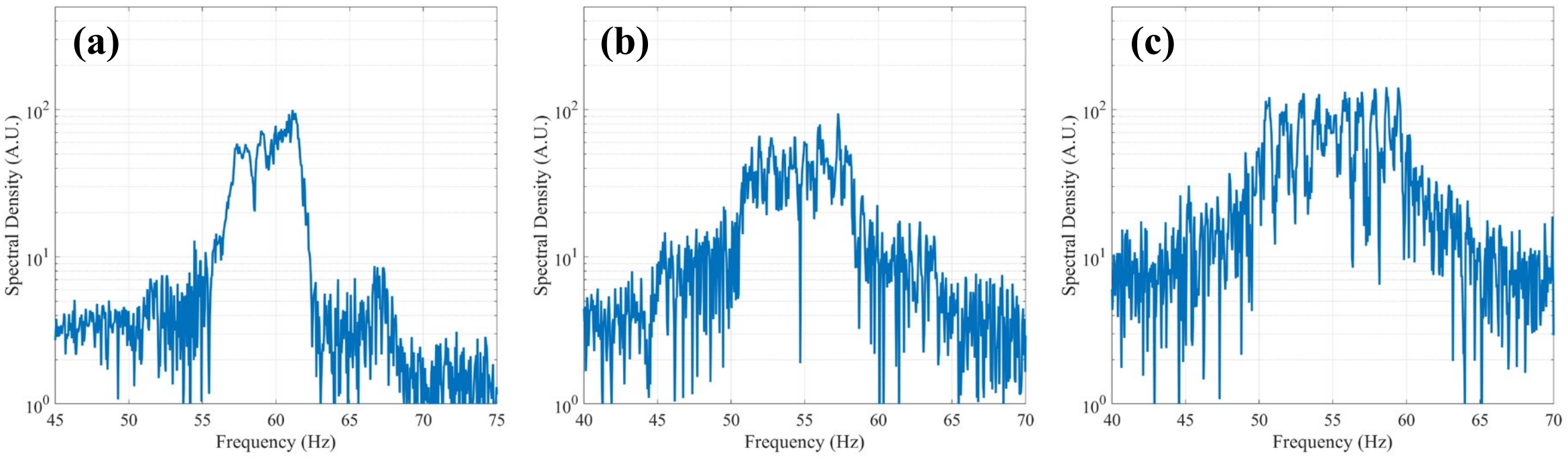

FIG. 3. The spectra of the beat signal for the actuator velocity of (a) 1 mm/sec, (b) 2 mm/sec, and (c) 4 mm/sec. Note that the date presented in (b) is the same as the data shown in FIG. 2(b).

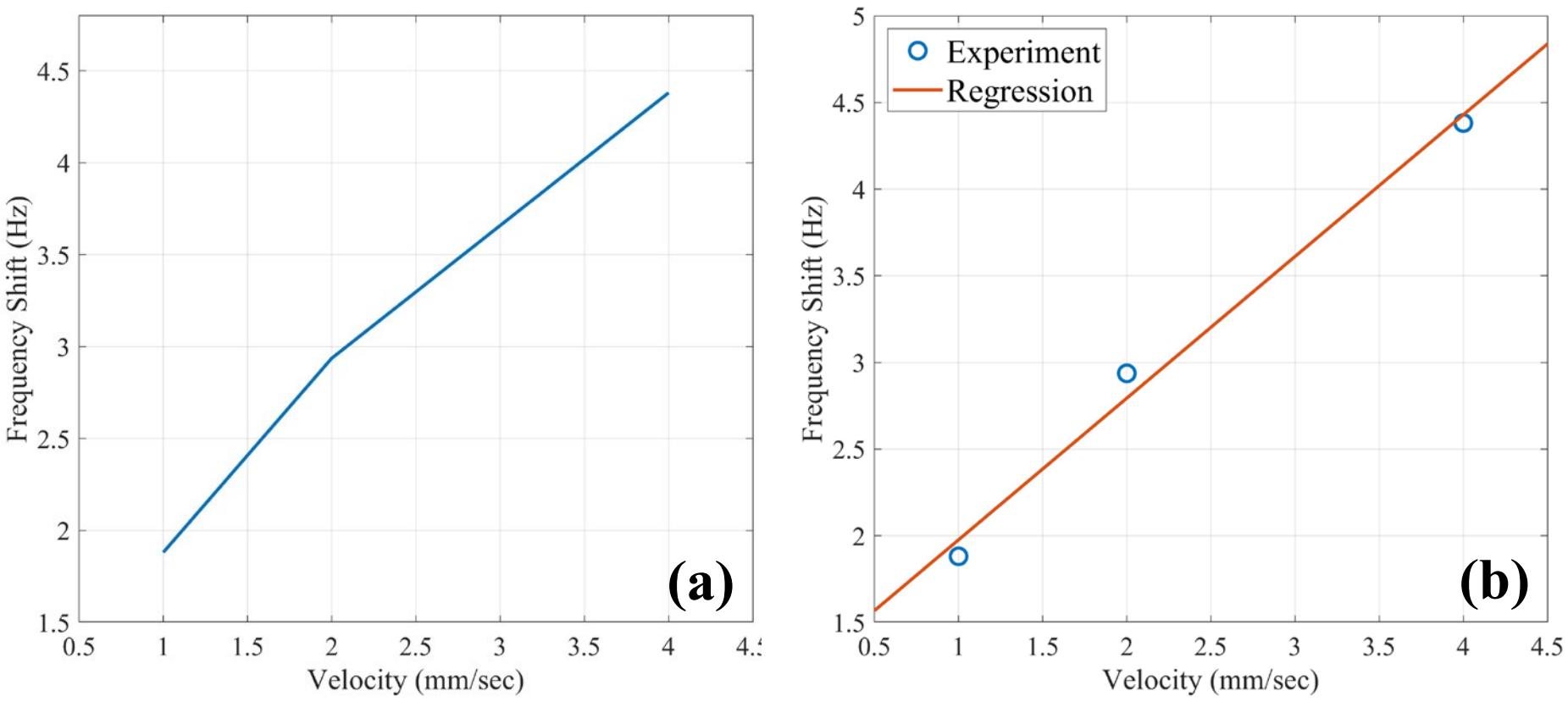

FIG. 4. (a) The measured frequency shift as a function of the actuator velocity. (b) The linear regression result of the experiment data.

The measured frequency shift as a function of the actuator velocity is shown in Fig. 4(a). As illustrated in Fig. 4(b), a linear fit to the three data points gives a slope of 0.82 ± 0.08 Hz/(mm/s) and an intercept of 1.16 Hz, where the uncertainty is the standard error from the fit. The frequency shift is proportional to the rotation rate of the optical bench. The offset is possibly due to a combination of factors, including uncertainties in measurements, noise in the beat signal spectra, and the actuator induced vibration that changes the optical alignments. We define the scale factor, $S$, as the ratio of the frequency shift (in Hz) and the actuator velocity (in mm/sec). As noted above, the frequency shift for an empty cavity is expected to be 29.2 Hz for an actuator velocity of 1 mm/sec. As such, the empty-cavity scale factor is $S_{EC} = 29.2$. From Eqn. (1), it follows that the scale factor for the subluminal RLG is given by $S_{RLG} = S_{EC}/n_g$, where the group index, $n_g$, is the reduction factor. From the fitted slope in Fig. 4(b), we get the value of the group index to be 36 ± 4.

We have also measured the group index of the Raman laser in each direction using a different approach by modulating the cavity length. By comparing the amplitude of this modulation with that of an empty cavity with the same length, we can determine the group index [15,23]. The ratio of the empty-cavity frequency shift to that of the Raman laser is the effective group index. For this measurement, we mix the Raman laser output with a portion of the Raman pump and record the resulting beat signal on a spectrum analyzer. The peak-to-peak value of the modulation of the beat signal is then compared with the value for an empty cavity. The group indices measured this way are ~34.7 and ~25.1 for the CW and CCW directions, respectively. It can be shown easily that the operational group index of the gyroscope, $\tilde{n}_g$, is given by the relation $1/\tilde{n}_g = \left(1/n_{g,CW} + 1/n_{g,CCW}\right)/2$. Therefore, we get that the value of the operational group index to be ~29.1. Details of the PZT calibration and measurement are given in the supplementary material. The operational group index determined using this approach is comparable to the value of $36 \pm 4$ obtained from the rotation measurement.

The results presented here are preliminary and subject to several limitations. The scale factor was extracted solely from three rotation rates, so the quoted uncertainty is the standard error of a linear fit to three points and does not necessarily capture all the systematic effects. The fit also gives a nonzero intercept of 1.16 Hz, which is still not completely understood. Some likely contributions include the drift of the beat note frequency during data acquisition or a bias in locating the spectral features due to the 1 Hz resolution set by the 1 second of constant rotation time. Possible causes for the difference between the group index inferred from the rotation data and the PZT-measured group index include temperature and pump-power drifts between the two measurements, unequal pump detunings for the two directions[24], and PZT non-linearity over the calibration range.

It is also possible, with suitable modification, to operate this non-degenerate RLG in the superluminal mode, by making use of both isotopes of Rb ($^{85}Rb$ and $^{87}Rb$), as demonstrated in Ref. 8 and Ref. 25. Briefly, the Raman gain process is used to generate the gain using $^{85}Rb$, just as shown in the case of the subluminal RLG described above. A complementary process is used to produce Raman depletion using $^{87}Rb$. Because of the extremely large enhancement in the scale factor and a highly non-linear behavior thereof expected for this case, various sources of noise and instability in the current apparatus must be suppressed very well before we can demonstrate measurement of rotation with a non-degenerate superluminal RLG. This effort is currently in progress.

In summary, we have demonstrated a lock-in free, non-degenerate RLG based on subluminal Raman lasers employing $^{85}Rb$ atoms in vapor cells. With this system we have demonstrated measurement of rotation and verified the prediction that the scale factor for such an RLG is reduced by the factor of the group index. It is predicted that the Schawlow-Townes linewidth (STL) of the laser is also reduced by a factor of the square of the group index. Since the minimum measurable rotation rate (MMRR) is proportional to the square-root of the STL, it is expected that the reduction in the STL exactly cancels the reduction in the scale factor, so that the MMRR for this subluminal RLG is expected to be the same as that of a conventional RLG for equivalent operating parameters, such as the output power for each laser, the empty cavity finesse, and the operating frequency. Unfortunately, because of experimental constraints as well as various sources of noise and instabilities, it has not been to possible to measure the STL precisely, as well as to determine the MMRR, in order to verify these expectations. Due to the strong non-degeneracy, this RLG is also expected to be free from the lock-in effect. In order to demonstrate this explicitly, it is necessary to measure very small rates of rotation. Again, for the reasons noted above, we have not been able to do this yet. Work is in progress to improve the experimental conditions to overcome these limitations. It should be noted also that the STL is proportional to the output power of the laser, so that the MMRR is expected to be proportional to the square-root thereof. In principle, the output power of the subluminal Raman laser can be much larger than the typical operating power of the lasers in a HeNe RLG, which is constrained[3,4,5] by the need to avoid mode competition even though two different isotopes are used for the gain in the two directions. As such, the non-degenerate subluminal RLG demonstrated here can reach a significantly higher sensitivity, while avoiding the complications and inaccuracies introduced by technique used for eliminating the lock-in effect.

# ACKNOWLEDGEMENTS

This work has been supported by AFOSR (FA9550-18-01-0401, FA9550-21-C-0003 and FA9550-23-1-0617), NASA (80NSSC22CA052), Defense Security Cooperation Agency (PO4441028735), Israeli MOD (4441185451), Israeli Innovation Authority (4692/1), Northwestern University by the Crown Family Fund and Tel Aviv University by the Center for Nanoscience & Nanotechnology.

# AUTHOR CONTRIBUTIONS

Z.Z., D.G., R.Z. and J.B. worked together to design and implement the experimental apparatus and analyze the data. J.S. and S.M.S. developed the concept underlying the experiment, and jointly supervised the experimental work.

# DATA AVAILABILITY

Data underlying the results presented in this paper are not publicly available at this time but may be obtained from the authors upon reasonable request.

# CONFLIC OF INTEREST

The authors declare no conflict of interest.

# Supplementary Material

## S1. Rotation mechanism and calibration of the bench rotation

The rotation mechanism for the optical bench consists of an assembly to produce actuation and a fixture assembly to define the center of rotation of the optical bench. The schematic is shown in Fig. 1(c) of the main text. The actuation assembly is a linear actuator mounted on a double T-slot aluminum rail. The aluminum rail is mounted on the optical bench, while the rod end of the actuator is in contact with an aluminum breadboard on the laboratory wall. This assembly can produce linear actuation as much as ~4 mm within linear region. The pattern of actuation is periodical with a trapezoidal-shaped driving signal. The fixture assembly consists of a heavy-duty ball bearing, a 1-inch-thick post, and a T-slot aluminum rail. The post is mounted on the optical bench, while the ball bearing connects the post and one end of the aluminum rail. The other end of the aluminum rail is clamped down to the wall of the laboratory structure. Under this configuration, the center of rotation of the optical bench is restricted to the center of the ball bearing. As such, the actuation gets transformed into a pure rotation about the center of the ball bearing.

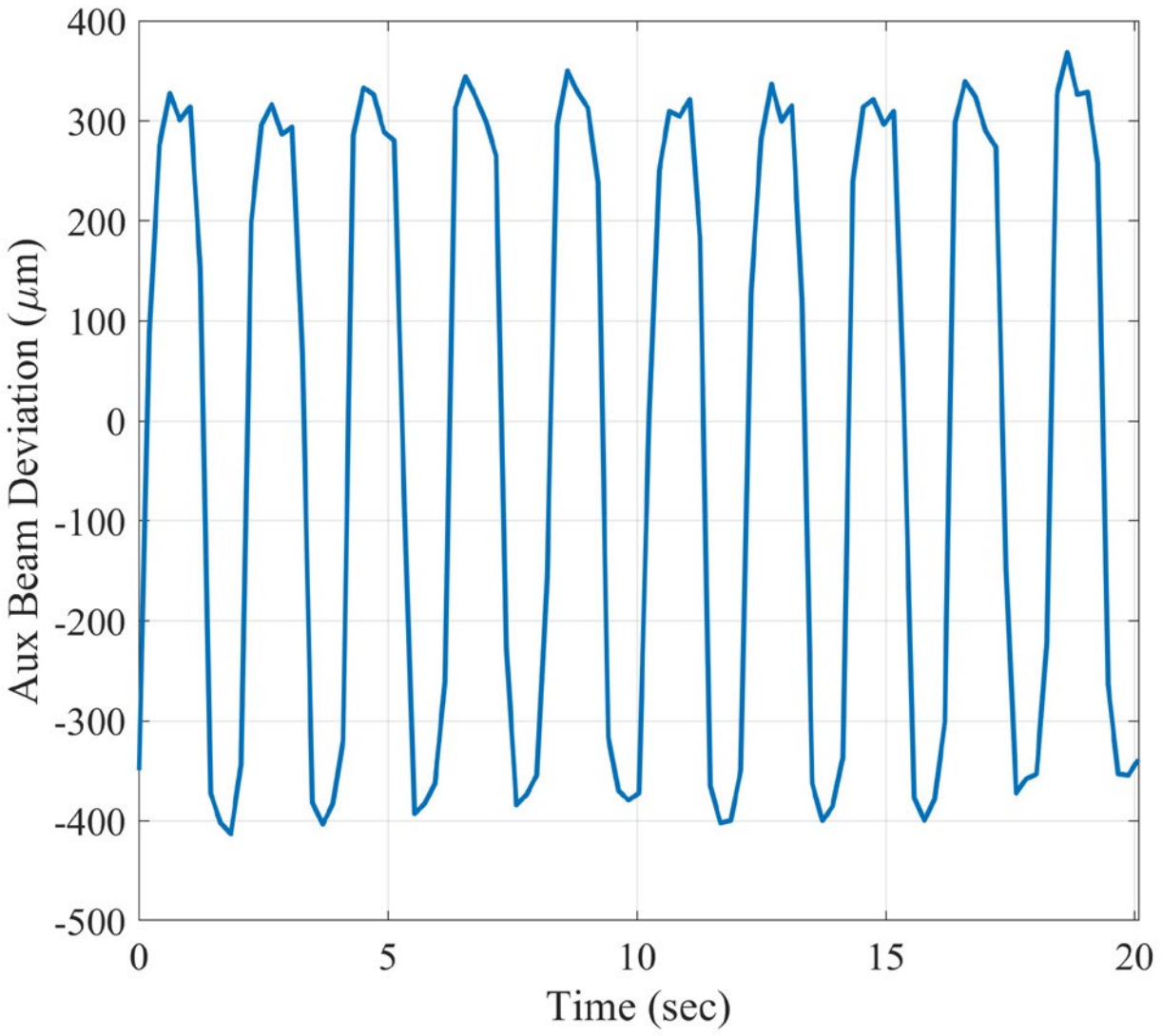

FIG. S1. A recording of the movement of the auxiliary beam using a beam profiler.

To test and calibrate the rotation motion, an auxiliary beam is sent from the optical bench and captured by a beam profiler mounted on an independent surface. The movement recording of the beam along with the driving signal applied to the actuator can be used to calculate the rotation rate of the bench. A typical beam movement recording is shown in Fig. S1. The rising edges and the falling edges correspond to a constant rotation rate but in the opposite direction. The trace is consistent with the driving signal of the actuator.

## S2. Simulated beat signal for the trapezoidal actuator drive

As discussed in the main text, the beat-signal spectrum contains multiple frequency components because of the waveform of the actuator drive. The driving signal applied to the actuator is of the form illustrated in Fig. S2(a). For this driving signal, in one period, the actuator accelerates from zero displacement at $t = 0$ to a constant velocity, $v$, and keeps moving at this velocity for 1 second. Then the actuator decelerates its velocity from $v$ to $-v$ and moves at this velocity for 1 second. The positive constant regions in Fig. S2(a) correspond to the rising edges of the trace in Fig. S1, and the negative constant regions in Fig. S2(a) correspond to the falling edges of the trace in Fig. S1. The resulting simulated beat signal has the shape as shown in Fig. S2(b). For illustration purposes, the parameters used to generate Fig. S2(b) are different from what is used in the experiment and the corresponding simulation. The center frequency and the maximum frequency shift used in Fig. S2(b) are 20 Hz and 15 Hz, respectively.

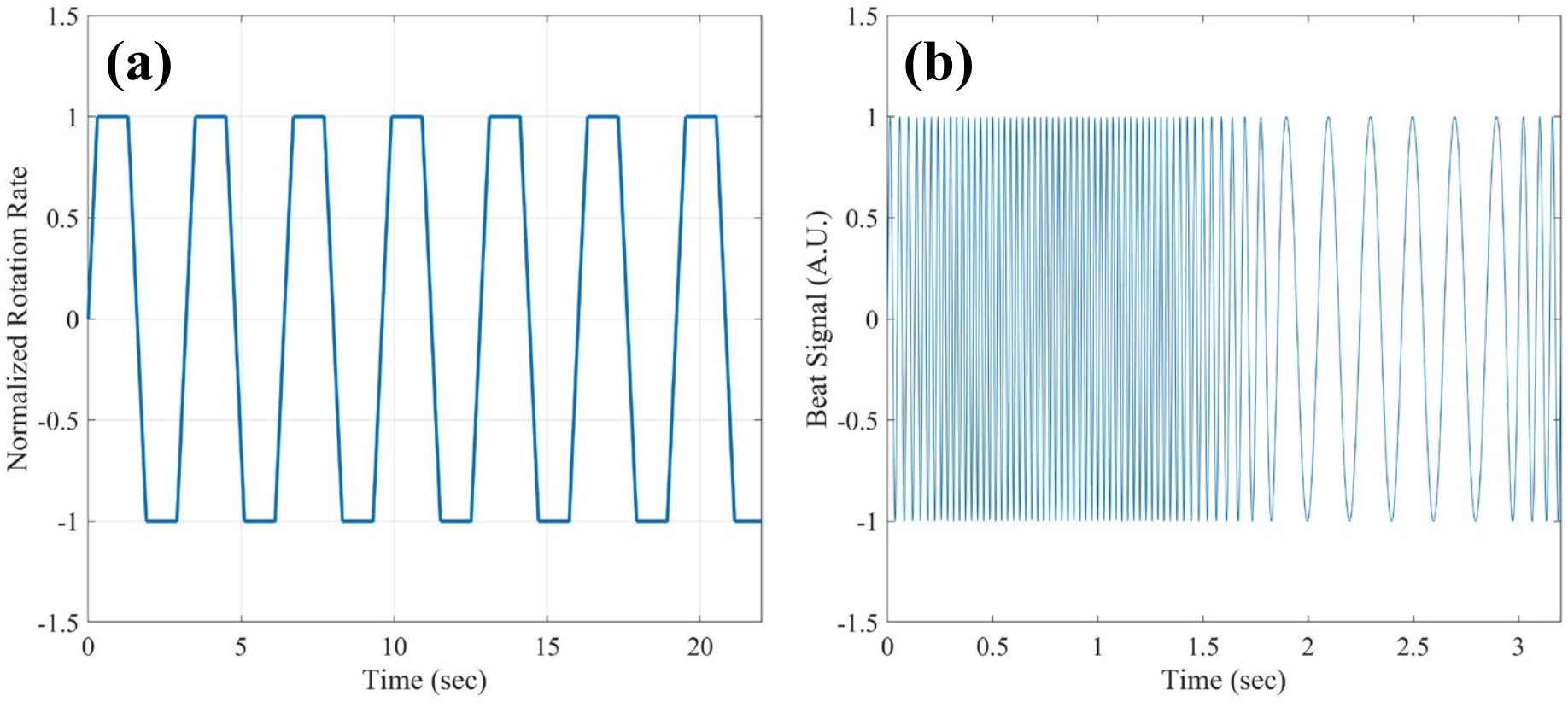

FIG. S2. (a) The simulated driving signal of the actuator. (b) The simulated beat signal in one period with exaggerated parameters for demonstration. The center frequency of the beat signal is 20 Hz, and the maximum frequency shift is 15 Hz.

## S3. Discrete Time Fourier Transform (DTFT) using MATLAB

When the RLG is stationary, the frequency of the beat signal between the two counter-propagating lasing beams is constant and can be tuned by the frequency difference between the two Acousto-Optic Modulators (AOMs) for the Counter-Clockwise (CCW) lasing beam. Ideally, this value should be set to zero. However, we found that for this choice it is difficult to resolve and measure the frequency shift due to the Sagnac effect when the RLG is experiencing rotation. After testing a few different choices for this beat frequency, we found that operating the RLG with a center frequency of ~50 Hz in the beat signal works well.

The spectral resolution of the recorded beat signal is limited to the inverse of its duration. To increase the resolution, we developed a MATLAB script to repeat the time signal and perform Discrete-Time Fourier Transform (DTFT), which effectively increases the length of the signal. After comparing the results obtained from the DTFT script, the Fast Fourier Transform (FFT) MATLAB function, and the spectrum analyzer block in the Simulink, we found that the results of the DTFT script and the FFT are very similar while the spectrum analyzer block gives a different result. The comparison of results produced using these three methods for the same beat signal is shown in Fig. S1. Therefore, we used the DTFT script to process the beat signal to extract the frequency information.

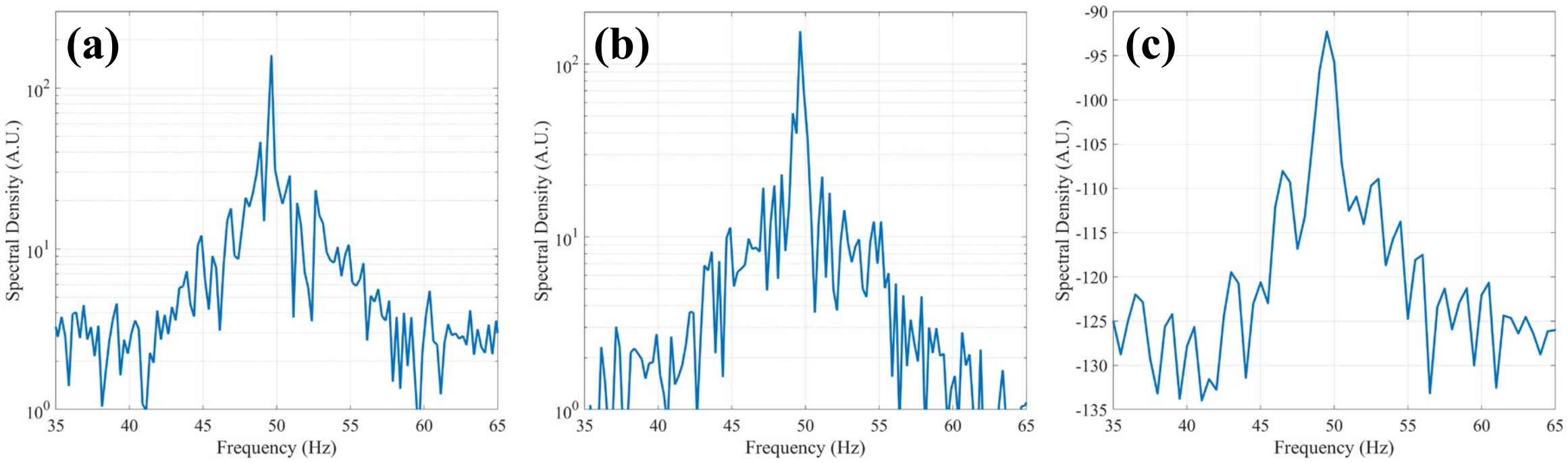

FIG. S3. The spectrum of the same beat signal with ~50 Hz center frequency using (a) the DTFT script, (b) the MATLAB FFT function, and (c) the spectrum analyzer block in Simulink.

The DTFT script functions as follows. Consider a given discrete signal in the time domain, $S(t)$, for the time span $[0, T]$ and the number of total samples $N_t$. The sampling rate (samples per second) is $f_s = N_t / T$. The Nyquist frequency of this signal is $f_s / 2$, which defines the upper frequency limit in the frequency domain for such a signal. The DTFT of $S(t)$ can be expressed as:

$$S(f) = \sum_{n=0}^{N_t - 1} S(ndt) e^{-i2\pi fndt} dt, \tag{S1}$$

where $dt$ is the sampling period given by $dt = T / (N_t - 1)$. Since the DTFT converts the time series into the frequency domain with the same length, we can find the frequency vector to be $[-f_s / 2, f_s / 2]$ with the number of total samples of $N_f = N_t$. Therefore, the resolution in the frequency domain is:

$$df = \frac{f_s}{N_f} = \frac{N_t / T}{N_f} = \frac{1}{T}. \tag{S2}$$

As can be seen, the frequency resolution is inversely proportional to the length of the time series, which also follows from the fundamental time-frequency uncertainty relation.

The repetition of the signal is performed using the following process:

$$S'(mdt) = \begin{cases} S(mdt), 0 \le m \le N_t - 1 \\ S\left[(m - N_t)dt\right], N_t \le m \le 2N_t - 1 \\ \vdots \\ S\left[(m - (M-1)N_t)dt\right], (M-1)N_t \le m \le MN_t - 1 \end{cases}, \tag{S3}$$

where $M$ is the number of repetitions of the time series. In Fig. S4(a), we show the original beat signal in the time domain (the upper plot) and the frequency domain (the lower plot). In Fig. S4(b), we show the beat signal repeated five times and the resulting signal in the time domain and the frequency domain. As can be seen, the grid resolution is increased in Fig. S4(b) compared to that in Fig. S4(a).

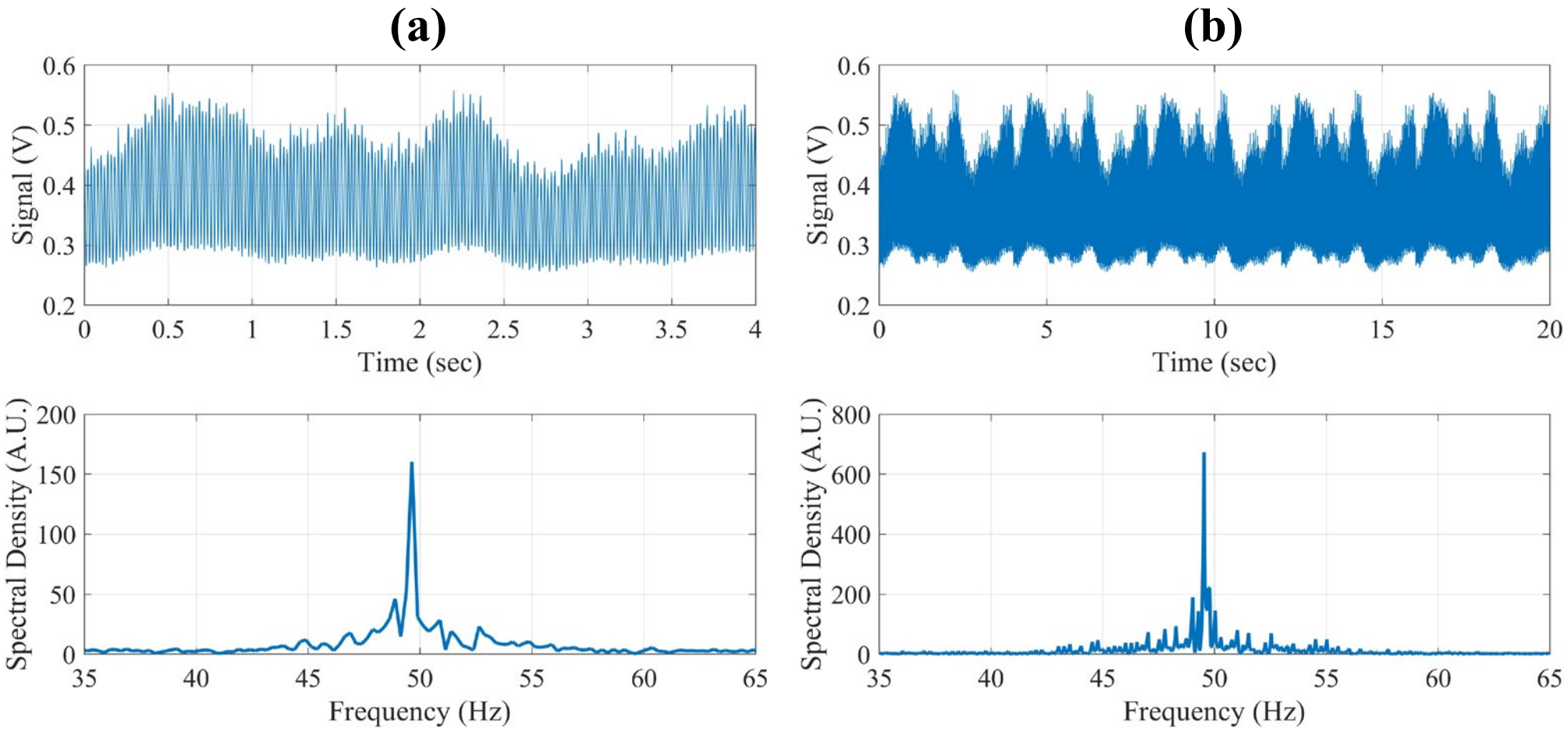

FIG. S4. (a) The original signal in the time domain (upper plot) and the frequency domain (lower plot). (b) the repeated signal in the time domain (upper plot) and the frequency domain (lower plot). The signals in the frequency domain are calculated using the DTFT method.

## S4. Group index measurement by cavity-length (PZT) modulation

To measure the group index independently of the rotation measurement, we apply a sinusoidal signal to a PZT that is attached to one of the cavity mirrors. To calibrate the voltage on the PZT to the cavity resonance frequency change, we first apply a ramping voltage to the PZT and measure the transmission signal of a probe beam sent through the cavity, as shown in Fig. S5. This is done in the passive mode, in the absence of the Raman pump and the optical pump, at a frequency far away from any Rb resonance. We can use the free spectral range (FSR) to determine the frequency shift caused by 1 V of the PZT voltage. The FSR of the laser cavity is ~1.172 GHz, which corresponds to ~96.07 V. Therefore, for 1 V applied to the PZT, the empty cavity resonance frequency would shift by ~12.2 MHz.

We then apply a sinusoidal signal with an amplitude of 3 V (peak-to-peak value of 6 V) to the PZT. The corresponding shift in the passive cavity resonance frequency would be ~73.2 MHz. We then switch to the active mode, with unidirectional lasing, and mix the Raman laser output with a portion of the Raman pump. The resulting beat signal is centered around the hyperfine splitting of the $5S_{1/2}$ states and moves back and forth due to the cavity length modulation. Since the beat signal is too weak to be demodulated using conventional methods, we make use of a spectrum analyzer and set the PZT modulation frequency to be 0.5 Hz. We recorded the output of the spectrum analyzer and extracted the peak-to-peak value of the modulation of the beat signal to determine the group index experienced by the laser. This method was applied to measure the group index for both directions. The group indices measured this way are ~34.7 and ~25.1 for the CW and CCW directions, respectively. The operative group index for the subluminal gyroscope, $\tilde{n}_g$, is given by the relation $1/\tilde{n}_g = \left(1/n_{g,CW} + 1/n_{g,CCW}\right)/2$, so that we get $\tilde{n}_g \simeq 29.1$.

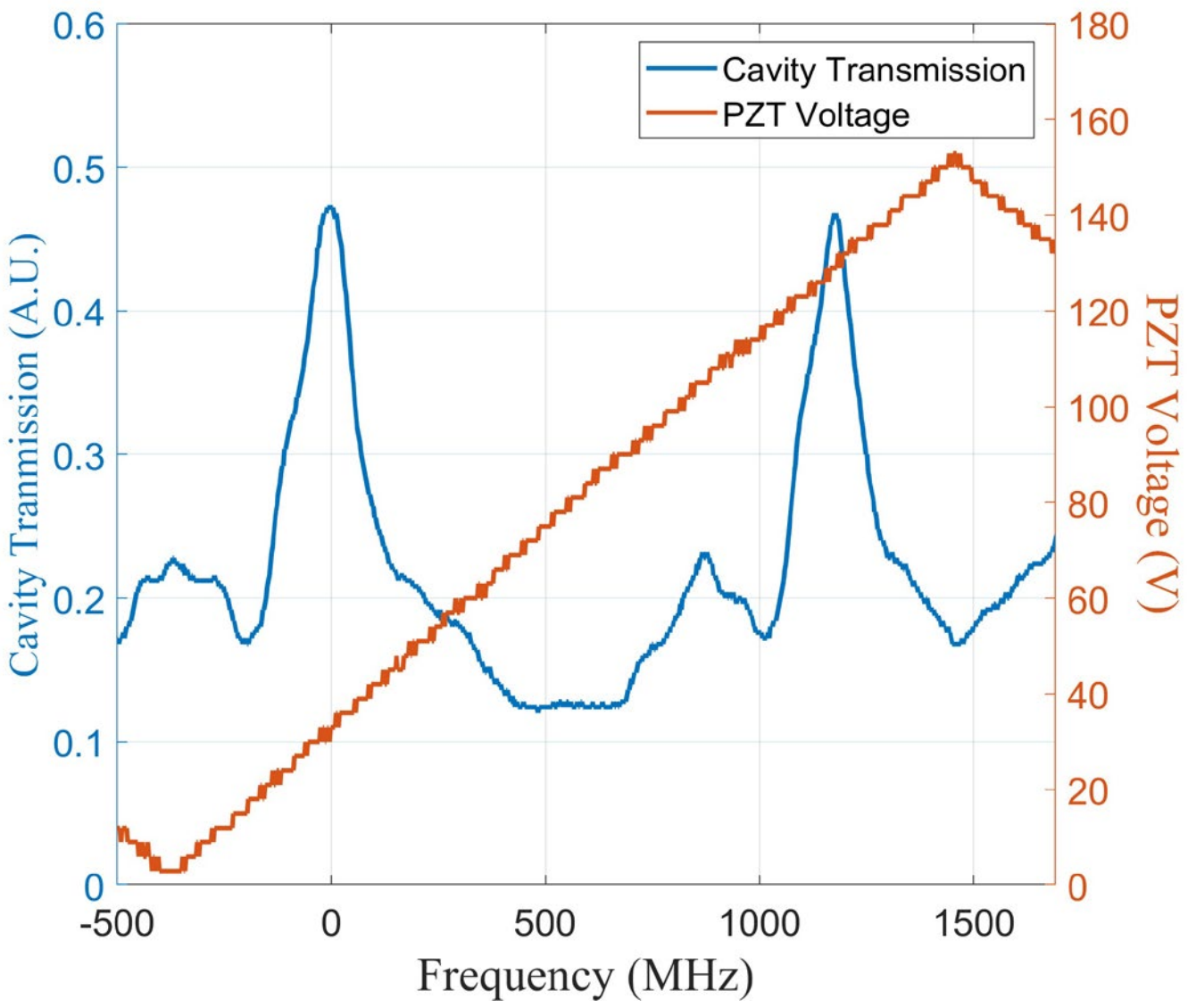

FIG. S5. Laser cavity transmission (blue trace) and the PZT voltage (red trace) as functions of frequency.